\documentclass[11pt,reqno]{amsart}
\usepackage[T1]{fontenc}
\usepackage{lmodern}
\usepackage[letterpaper,textwidth=5.95in,textheight=8.45in,centering]{geometry}
\usepackage{amsmath,amssymb}
\usepackage{booktabs}
\usepackage[hidelinks,pdfusetitle]{hyperref}
\newtheorem{theorem}{Theorem}[section]
\newtheorem{lemma}[theorem]{Lemma}
\newtheorem{corollary}[theorem]{Corollary}
\newtheorem{proposition}[theorem]{Proposition}
\theoremstyle{definition}

\theoremstyle{remark}
\newtheorem{remark}[theorem]{Remark}
\numberwithin{equation}{section}

\newcommand{\E}{\mathbb E}
\newcommand{\PP}{\mathbb P}
\newcommand{\eps}{\varepsilon}
\newcommand{\one}{\mathbf{1}}
\newcommand{\norm}[1]{\lVert#1\rVert}

\newcommand{\doi}[1]{\href{https://doi.org/#1}{\nolinkurl{doi:#1}}}
\newcommand{\eprint}[1]{\href{https://arxiv.org/abs/#1}{\nolinkurl{arXiv:#1}}}
\allowdisplaybreaks[1]

\newcommand{\lo}{\log_2}
\newcommand{\OR}{\operatorname{OR}}
\newcommand{\F}{\mathcal F}
\newcommand{\FF}{\mathbb F_2}
\newcommand{\Ustar}{U_*}
\newcommand{\zero}{\boldsymbol 0}

\title[Adaptive inclusion--exclusion and model pool selection]{A negative answer to Linial and Nisan's\\
adaptive approximate inclusion--exclusion question\\
and a sharp threshold for model pool selection}
\author{Andrew Gao}
\author{William Gao}
\thanks{Both authors are at Stanford University.}
\date{}
\hypersetup{pdftitle={A negative answer to Linial and Nisan's adaptive approximate inclusion-exclusion question and a sharp threshold for model pool selection},pdfauthor={Andrew Gao and William Gao}}

\begin{document}

\begin{abstract}
We give a negative answer to Linial and Nisan's question on
adaptive approximate inclusion--exclusion. For $n$ sets in a universe
of size $U=2^{\lceil\sqrt n\rceil}$, estimating the union size to
relative error $1/5$ with success probability $2/3$ requires
$2^{\Theta(\sqrt n)}$ exact intersection queries in the worst case,
even for randomized adaptive algorithms. Each answer has only
$O(\sqrt n)$ bits. Thus no query bound polynomial in $n$ and
$\log U$ is possible. We determine the logarithm of the query
complexity up to constant factors as a function of $n$, $U$ and
the accuracy, for both relative and additive error. The proof
constructs two distributions on finite set systems that separate
union sizes while keeping adaptive transcripts close in total variation.

This yields a sharp error threshold for model selection. A pool
covers an example if at least one member solves it. Suppose every
model has accuracy $1/2$ and all pairwise outcome tables are known.
Choosing between two pools of $n$ models within any fixed additive
tolerance below $1/2$ of the better coverage can still require
$2^{\Omega(\sqrt n)}$ queries counting simultaneous successes.
At tolerance $1/2$ either pool always suffices. On a benchmark
of $M$ examples, $2nM$ queries suffice for exact selection.
We formalize a fixed-error lower bound for union estimation in Lean.
\end{abstract}
\maketitle

\section{Introduction}

Linial and Nisan~\cite[\S6, problem 1]{LN} asked whether one can
efficiently approximate the size of a union by choosing which
intersections to count after seeing earlier answers. The difficulty
is to find inputs that defeat a randomized strategy without knowing
which intersections it will ask about. We construct a pair of input
distributions that works for all strategies below the query bound.

The same obstruction arises when choosing a pool of predictors.
A router can only succeed on examples that at least one of its models
solves. How much information does it take to compare two pools by
this upper bound on routing accuracy?

Let $Y_{ji}$ indicate whether model $i$ solves example $j$ of a
benchmark of size $M$. The \emph{coverage} of a pool $P$ is
\[
    v(P)=\frac1M\sum_{j=1}^M \max_{i\in P} Y_{ji}.
\]
One query selects any nonempty set of columns, possibly from both
pools, and returns the exact number of rows where all selected
entries are one. The next selection may depend on all earlier answers.

Even exact pairwise data leave room for large differences. Consider
two pools on four examples. The strings give the success indicators
of three models in each pool.
\[
\begin{array}{c@{\qquad}cccc@{\qquad}c}
 \toprule
 & 1 & 2 & 3 & 4 & \text{Coverage}\\
 \midrule
 P & 000 & 011 & 101 & 110 & 3/4\\
 P'& 111 & 100 & 010 & 001 & 1\\
 \bottomrule
\end{array}
\]
Every model solves half the examples. Within either pool every pair
takes each of its four possible values once. Swapping the pools
complements each column and preserves even the cross-pool pairwise
tables. Here a single triple count distinguishes the two cases.

This objective is the empirical binary case of the best-of-pool
criterion of Stouras et al.~\cite[eq.~(2)]{SCLS}. For retrieval,
$Y_{ji}=1$ can mean that the first $k$ results of retriever $i$
contain a relevant document for query $j$. Then $v(P)$ is the hit
rate of the pooled candidates before reranking. For prediction,
subtracting the best individual accuracy gives the empirical
outcome-oracle gain of Shihab et al.~\cite[\S3.1]{SAS}.
A learned router may realize less. Both the objective and the
information supplied to the evaluator matter. With the full table,
one pass over the rows gives the answer. Even a single count of
simultaneous \emph{failures} for the whole pool gives its coverage
by subtraction.

\subsection{Choosing between two pools}\label{sec:pools}
Consider two disjoint pools
$P_1,P_2$ of $n$ models each. Distinct models may have identical
outcomes. The evaluator starts with the pool sizes, benchmark size, individual
accuracies and all pairwise $2\times2$ outcome tables, including
pairs across pools. Its only further access is by joint success
queries as defined above.

\begin{theorem}\label{thm:selection}
Fix $0\le\eta<1/2$. For all sufficiently large $n$ there exists
$M=2^{\Theta_\eta(\sqrt n)}$ such that, on benchmarks of size $M$
where every model has accuracy $1/2$, selecting $P\in\{P_1,P_2\}$ with
\[
       v(P)\ge\max\{v(P_1),v(P_2)\}-\eta
\]
with probability at least $2/3$ on every input has worst-case
query complexity $2^{\Theta_\eta(\sqrt n)}$.
\end{theorem}

The threshold is sharp since every such pool has coverage in
$[1/2,1]$. The benchmark size is essential. Recovering the two
histograms by Section~\ref{sec:upper} costs at most $2nM$ queries
and gives exact coverage. This proves the upper bound and gives
polynomial cost for polynomial-size benchmarks. We prove the lower
bound in Section~\ref{sec:selectproof}.

\subsection{The underlying union problem}\label{sec:union}
Identify each model with its set of successes. The resulting
estimation problem makes sense for arbitrary sets.

Let $A_1,\ldots,A_n\subseteq[U]$. The only information available about
the sets consists of answers to queries
\[
                    S\longmapsto C(S)=\left|\bigcap_{j\in S} A_j\right|,
                    \qquad S\subseteq[n].
\]
Here $[n]=\{1,\ldots,n\}$, $n$ and $U$ are known, and $C(\varnothing)=U$.
Each answer is an exact integer. Our aim is to estimate
$a=|\bigcup_{j=1}^n A_j|$.

What adaptivity adds is the freedom to choose a large intersection
only when smaller counts suggest it will be informative. The proof
has to control that choice even when it depends on private coins.

Write $Q_{\rm add}(n,U,\eps)$ for the minimum worst-case number of
queries among randomized algorithms returning a real number $\hat a$
such that
\[
                     \PP\{|\hat a-a|\le\eps U\}\ge 2/3
\]
on each input. Define $Q_{\rm rel}$ analogously with $\eps a$ in
place of $\eps U$, so that an input with $a=0$ requires the answer
zero on success. Each query may depend arbitrarily on the previous
answers and on private randomness. We charge only for queries.
In particular, the procedure may use unlimited computation.

\begin{theorem}\label{thm:main}
For $n,U\ge1$, $0\le\eps\le1/5$ and $Q$ equal to either $Q_{\rm add}$
or $Q_{\rm rel}$, we have
\begin{equation}\label{eq:rate}
 \lo(1+Q)\asymp
 \lo(n+1)+\min\left\{\lo(U+1),\,n,\,\sqrt{n\lo(1/\eps)}\right\}.
\end{equation}
We interpret $\lo(1/0)$ as infinity. The constants are absolute.
The upper bound holds for deterministic algorithms.
\end{theorem}

In particular, taking $U=2^{\lceil\sqrt n\rceil}$ and $\eps=1/5$
rules out a query bound polynomial in $n$ and the bit length of an
answer. Sets on a finite universe with uniform measure are already a special
case of the events in~\cite{LN}. The dependence on $U$ matters. One can
recover the entire table of membership patterns in at most $nU$
queries~\cite{NA,CH}. Thus a polynomial bound in $n$ and $U$ is
possible even for exact recovery. The comparison in \eqref{eq:rate}
is on the logarithm of the query count. We also give a matching
bound on the count itself for exact recovery when $U\le n$.

\subsection{A reduction for pool selection}\label{sec:selectproof}
\begin{proof}[Proof of the lower bound in Theorem~\ref{thm:selection}]
Choose $0<\delta<1/10$ with $1/2-3\delta>\eta$. We will use two
distributions on $n$ sets with nearly indistinguishable transcripts.
In one, very few examples are covered. In the other, almost all
examples are covered even though each individual success rate is
small.

We use the construction in the proof of Proposition~\ref{prop:formal}
with the following changes of parameters.
Choose a constant $A>1$ large enough that
$2\sum_{s\ge1}(As^2-1)^{-1}\le\delta$. Take $b$ with $e^{-b}\le\delta$.
Put $p=b/n$, $d=\lfloor c\sqrt n\rfloor$, $q=2^d$, where $c>0$
is small enough that $Abc^2\le\min(\delta,2^{-80})$.
In that proof use $z_j=A(j-d)^2$ in the formula for $\kappa_j$,
and $1-\delta$ in place of $0.99$ in the two rate mixtures.
Indeed $\kappa_d=1$ and $\sum_{j\ne d}|\kappa_j|\le\delta$,
so both assignments can be filled to mass one at rate $p$.
The finite-difference proof of~\eqref{eq:center} is unchanged
because the new nodes are still quadratic in $j$.
All rates are at most $\min(\delta,2^{-80})$ for large $n$.
Thus the hypotheses of Lemma~\ref{lem:transfer} hold.
The first mixture puts mass at least $1-\delta$ at rate zero.
Every rate in the second is at least $p$, so its probability of
the all-zero vector is at most $e^{-b}$.

Apply that lemma with $U=q^{72}+q^{71}$. For a table let
$c_i=|A_i|$ and $a=|\bigcup_i A_i|$. Part (2), applied to $\OR$
and $x_1$, gives the following events with probability $1-o(1)$
in their respective laws:
\[
  \text{law 0: }a/U\le 2\delta,\qquad
  \text{law 1: }a/U\ge 1-2\delta,\quad c_1/U\le2\delta .
\]
Append a block of $U$ examples on which model $i$ solves just the
first $U-c_i$. Each model now has accuracy $1/2$. The padded
intersection count for nonempty $S$ and the resulting coverage are
\[
   C'(S)=C(S)+U-\max_{i\in S}c_i,\qquad
   v=\frac{a+U-\min_i c_i}{2U}.
\]
Hence law 0 gives $v\le1/2+\delta$ and law 1 gives $v\ge1-2\delta$
on these events.

Draw two tables independently and use the Cartesian product of
their padded example sets as the benchmark, so $M=4U^2$.
Pool $i$ reads only coordinate $i$. A joint query with parts
$S_1,S_2$ returns $C'_1(S_1)C'_2(S_2)$, where $C'_i(\varnothing)=2U$.
Compare the assignments of laws $(0,1)$ and $(1,0)$. Holding either
table fixed, a deterministic selector using $Q$ queries can be
simulated with at most $n+\binom n2+Q$ queries on the other raw
table. The first two terms supply the singletons and all pairwise
tables, and each further query costs at most one. In fact every
cross-pool pair has all four cell counts equal to $M/4$.

If this budget is at most $q$, changing one law changes the
probability of choosing the first pool by at most $8q^{-3}$ by
part (1) of Lemma~\ref{lem:transfer}. Average over the fixed table
and change the two laws successively. The total change is at most
$16q^{-3}$. In the first experiment only the second pool is
admissible with probability $1-o(1)$, and conversely in the other.
For each fixed random tape the two success probabilities thus sum
to at most $1+16q^{-3}+o(1)$, uniformly in the tape. Averaging
over tapes contradicts the required sum of at least $4/3$.
Since $q$ eventually dominates $n^2$, this proves the lower bound.
\end{proof}

One may even allow each query to require failures on a further
set of at most $b_n=o(\sqrt n)$ models. Expanding their failure
indicators as $1-Y_{ji}$ simulates each query by at most $2^{b_n}$
success counts, preserving the exponential lower bound.

\subsection{Fixed intersections and adaptive queries}

An element of the universe has a membership pattern
$x\in\{0,1\}^n$. For $S\subseteq[n]$ write $x^S=\prod_{j\in S}x_j$.
If $\mu$ is the empirical law of the patterns, then $C(S)/U$ is
$\E_\mu x^S$ and $a/U$ is $\E_\mu\OR(x)$, where $\OR(x)=\one_{\{x\ne\zero\}}$.

For unrestricted probability laws on patterns and a fixed family
$\F$ of queries, the largest difference in union probabilities
between laws agreeing on $\F$ equals
\begin{equation}\label{eq:dual}
 2\inf_{b,c_S}\left\|\OR-b-\sum_{S\in\F}c_S x^S\right\|_\infty .
\end{equation}
This is the fixed-family identity of Samorodnitsky
\cite[\S6, (15)--(16)]{Sam}. Include the empty query, which
supplies the constant, and replace his indicator of zero by its
complement. See also Sherstov \cite[Theorem 1.1 and (4.7)]{Sher}
for general targets on complete initial levels. A signed measure of $\ell_1$ norm one annihilating the constant and the monomials in
$\F$ has positive and negative parts of mass $1/2$ each. Conversely,
half the difference of any two feasible laws has norm at most one
and annihilates that space. This proves \eqref{eq:dual} by the dual
formula for distance to a subspace.

For complete initial levels $|S|\le d$, polynomial approximation
underlies the work of Linial and Nisan~\cite{LN}, Kahn, Linial and
Samorodnitsky~\cite{KLS}, Jimbo and Maruoka~\cite{JM}, and
Sherstov~\cite{Sher}. For arbitrary
fixed lists, the approximate monomial bound of Buhrman and de Wolf
\cite[Theorem 8 and Appendix D]{BdW}, applied to $\OR$, already
gives an exponential lower bound through \eqref{eq:dual}. See also
\cite[\S1.1]{CDL} for the restriction argument.

For clarity, consider first the case of a deterministic adaptive
algorithm and unrestricted laws. Start with two laws on $m$ bits
whose monomial means agree through degree $d$ but whose probabilities
of a nonzero vector differ by $g$. Embed the first law into a uniform
$m$-subset $R$ of $[n]$ and fill the remaining coordinates with zeros.
Run the algorithm on the resulting mixture. For a list of $q$ queries
at most a fraction $q(m/n)^{d+1}$ of the choices of $R$ contain a
queried set of size greater than $d$. Replace the first law by the
second on all other choices of $R$. Every answer on the path stays
the same, while the target changes by at least
$g(1-q(m/n)^{d+1})$. Thus the deterministic obstruction follows by a short modification
of the dilution argument in \cite[Theorem~4, part~(2)]{LN}.
Even a finite realization with polynomial answer length follows
directly for rational symmetric witnesses. On the weight grid
$0,\ldots,m$, maximize the union gap subject to matching the
$d$ binomial moments and the two normalizations. A basic optimum
has at most $d+2$ nonzero weights. By Cramer's rule the common
denominator has polynomial bit length, as do the extra factors
$\binom mj$ for the active layers and $\binom nm$ for the embeddings.
This denominator works for every choice of which components
to replace.

For a randomized algorithm this replacement can depend on the random
tape. Such a construction need not disprove a pointwise probability
of success of $2/3$. There is also the issue of realizing all the
laws with the prescribed denominator $U$. We deal with both problems
by constructing two distributions on actual inputs before the random
tape is drawn. The inputs have a common denominator with only
$O(\sqrt n)$ bits in the fixed-error lower bound.

\subsection{Outline of the lower bound}

We start with two laws on patterns which agree on small monomials
and have very small means on all large monomials. A sample from
one law gives a finite table. The sample counts at small monomials
will fluctuate, and an investigator who receives exact integers can
exploit even a difference of one. We therefore add a second, smaller
table with random multiplicities.

Run the algorithm on a reference oracle which keeps the second table
but uses common, rounded expectations for the small monomials in the
first table. Its path is independent of the sample from the first
table. On that path we can correct the fluctuations with a small
integer translation of the multiplicities in the second table.
The translation depends on the path, but the translated input
reproduces that path. Consequently translations on distinct path
classes have disjoint images. This observation will let us bound
the change in probability without summing an error over the paths
of a decision tree.

For related ways of comparing the probabilities of individual
adaptive histories see Denisov et al.\ \cite[Proposition~2.1 and
Appendix~D]{Den}. Palit and Yoshida \cite[Lemmas~3.19--3.20]{PY}
use shifts of discrete random variables to preserve adaptive
answers in submodularity testing. In our setting the counts for
all queried intersections must come from a single nonnegative
integer table.

\section{Integer interpolation}\label{sec:interp}

Let $d\ge1$ be an integer and put $q=2^d$. Throughout this section
assume $n\le q$. A query of order at most $d$ will be called small.
The following lemma gives one collection of patterns for all possible
query lists. Only the integer coefficients depend on the list.

\begin{lemma}\label{lem:interp}
Set $L=q^8$ and $H=q^{13}$. There are patterns $v_1,\ldots,v_H$
in $\{0,1\}^n$, possibly repeated, with the following property.
For each family $\F$ of at most $q$ nonempty subsets of $[n]$ and
each small $S\in\F$, there are integers $c_j=c_j(S,\F)$ satisfying
\begin{equation}\label{eq:interp}
 |c_j|\le q^4,\qquad \sum_{j=1}^H c_j=0,\qquad
 \sum_{j=1}^H c_j v_j^T=L\one_{\{T=S\}}\quad(T\in\F).
\end{equation}
\end{lemma}

\begin{proof}
Use $q^5$ independent blocks of $L$ patterns. For each block choose
a uniform subset $R$ of $[n]$ and, independently, uniform vectors
$h_1,\ldots,h_n$ in $\FF^{8d}$, mutually independent. The patterns
in this block, indexed by $z\in\FF^{8d}$, are
\[
 v(z)_i=\begin{cases}
          h_i\cdot z & i\in R,\\
          0 & i\notin R ,
        \end{cases}
\]
where the product is in $\FF$ and its value is read as a bit.

Fix $\F$ and $S$. The probability that $R$ contains $S$ and contains
no $T\in\F$ of size greater than $2d$ is at least
\[
                  2^{-d}-q2^{-2d-1}=\frac{1}{2q}.
\]
For such $R$ let $\mathcal K$ be the family of all subsets of the
surviving $T\in\F$, those with $T\subseteq R$. It contains the empty
set and has at most $q2^{2d}=q^3$ members. With conditional
probability at least $1/2$, the map
\[
                   A\longmapsto h(A)=\sum_{i\in A}h_i
\]
is injective on $\mathcal K$. Indeed two distinct sets collide with
probability $1/L$, since their symmetric difference is nonempty.

Consider an arbitrary multilinear polynomial
$P(x)=a_\varnothing+\sum_{T\in\F}a_T x^T$. Setting the coordinates
outside $R$ to zero preserves $a_S$. On the remaining variables its
Walsh expansion has the form
\[
 P|_R(x)=\sum_{A\in\mathcal K}\beta_A
                    \prod_{i\in A}(1-2x_i).
\]
On our block the product in this expression is
$(-1)^{h(A)\cdot z}$. When the map on $\mathcal K$ is injective,
orthogonality gives
\[
              L\beta_A=\sum_z P(v(z))(-1)^{h(A)\cdot z}.
\]
This is the collision-free case of the Walsh subsampling identity,
see for example \cite[Proposition 1]{SP} and
\cite[Proposition~14 and Lemma~15]{CI}. Extracting the coefficient
of $x^S$ yields
\[
 La_S=\sum_z P(v(z))\,(-2)^{|S|}
                 \sum_{\substack{A\in\mathcal K\\ A\supseteq S}}
                       (-1)^{h(A)\cdot z}.
\]
The integer multiplying each evaluation has magnitude at most
$q|\mathcal K|\le q^4$. Set all coefficients outside this block to
zero. Taking $P=1$ and $P=x^T$ in turn proves \eqref{eq:interp}.

The probability that a given pair $(\F,S)$ has no suitable block is
at most $\exp(-q^4/4)$. There are at most $q(2^n)^q$ pairs, by padding
a list with empty sets and marking one position. For $q\ge2$ and
$n\le q$ the product of these bounds is less than one. We may
therefore fix the blocks, and then one choice of coefficients for
every pair, independently of the algorithm.
\end{proof}

\begin{remark}
Local correction gives another derivation of the interpolation
principle. We give the connection to Kuperberg, Lovett and Peled
\cite[Claims~3.4 and~4.9, proof of Lemma~4.8]{KLP}, since even
unit coefficients and $L=1$ suffice with a different design.

For $q\ge16$ condition on a successful mask $R$ as above, and write
$V(x)=(x^T)_{T\in\mathcal K}$ on its cube. A common bitwise
translation modulo two acts linearly on these vectors, by downward closure.
Take $r=q^5$ independent uniform points on the cube. Call an index
essential if it occurs in no relation among their evaluation
vectors with coefficients in $\{0,\pm1\}$ and with nonzero
coefficient there. All subset sums on the essential indices are
distinct, so there are at most $q^3\log_2(r+1)\le r/4$ such indices.
Choose a uniform index independently and translate all points
so the chosen one becomes a prescribed $y$. Before conditioning
on whether the index is essential, the other $r-1$ points are
still independent uniform points. Thus with probability at least
$3/4$ their evaluations represent $V(y)$ with coefficients
$0,\pm1$.

At every mask generate $q$ groups of $q$ independent lists of
$r-1$ points, without knowing the queries. For a successful mask
assign a different group to each $y=\one_B$, $B\subseteq S$.
With probability at least $1-q4^{-q}$ all representations exist.
Their alternating sum with signs $(-1)^{|S|-|B|}$ is the unit
vector at $S$. The empty coordinate ensures zero total coefficient.
The preceding union bound with $q^5$ masks now gives a common
list of at most $q^{12}$ points. We use the Walsh construction
for the explicit parameters in the rest of the paper.
\end{remark}

\section{An indistinguishability lemma for integer tables}\label{sec:transfer}

For a probability law $\mu$ on $\{0,1\}^n$, write $p_\mu(S)=\E_\mu x^S$.
For probability laws on a finite set use
$d_{\rm TV}(P,Q)=\sup_E|P(E)-Q(E)|$.

\begin{lemma}\label{lem:transfer}
Let $q=2^d\ge\max(n,4)$ and $\Ustar=q^{72}+q^{71}$. Let
$\mu_0,\mu_1$ be laws satisfying
\begin{align}
 p_{\mu_0}(S)=p_{\mu_1}(S)&=:p(S) &&(|S|\le d),\label{eq:small}\\
 p_{\mu_i}(S)&\le 2^{-80|S|} &&(|S|>d,\ i=0,1).\label{eq:large}
\end{align}
For any $U\ge\Ustar$ there exist two distributions on inputs of size
$U$, fixed independently of the algorithm, with these properties.
\begin{enumerate}
\item For any deterministic algorithm making at most $q$ queries,
each transcript law is within $4q^{-3}$ in total variation of a
common law, which may depend on the algorithm.
\item For $l=\lfloor U/\Ustar\rfloor$, $\alpha=lq^{72}/U$, and
each fixed function $f:\{0,1\}^n\to[0,1]$ with $f(\zero)=0$,
the empirical mean $\bar f$ on input $i$ satisfies
\[
 \PP\big\{|\bar f-\alpha\E_{\mu_i}f|>q^{-1}+q^{-2}\big\}\le q^{-60}.
\]
\end{enumerate}
\end{lemma}

\begin{proof}
Take the patterns of Lemma~\ref{lem:interp}, set $M=q^{64}$ and
$W=q^{58}$, and fix $i\in\{0,1\}$. Independently draw
\[
 X_1,\ldots,X_M\ \text{with law }\mu_i,\qquad
 Y_1,\ldots,Y_H\ \text{uniform on }\{0,\ldots,W-1\}.
\]
Use $L$ copies of each $X_\ell$, and for each $j$ use $Y_j$ copies of
$v_j$ and $W-Y_j$ copies of $\zero$. There are $ML+HW=\Ustar$
patterns. Repeat each of these $l$ times and fill the remaining
positions with $\zero$. Assign the resulting patterns to the elements
of $[U]$ in a fixed order. All answers are now determined. Part~(2)
follows from the bound $lHW/U\le1/q$ for the contribution of the
second group, and Chebyshev's inequality for the sample average
of $f(X_\ell)$ with tolerance $q^{-2}$.

To prove part~(1), put $D=q^{39}$ and draw $y$ uniformly in the
smaller box
\[
        \mathcal I=\{D,\ldots,W-1-D\}^H .
\]
Run the algorithm on the following reference answers to nonempty
queries, returning $U$ on the empty query,
\begin{equation}\label{eq:ref}
  l\left(L\,a(S)+\sum_{j=1}^H y_j v_j^S\right),\qquad
  a(S)=
  \begin{cases}
   \lfloor M p(S)\rfloor & |S|\le d,\\
   0 & |S|>d .
  \end{cases}
\end{equation}
The answers need not describe a consistent table for unasked queries.
Extend the decision rule arbitrarily to impossible histories while
respecting the query cap. Let $\F$ be the distinct nonempty queries
made on this run. They depend on $y$ and are independent of the
sample $X=(X_1,\ldots,X_M)$.

Let $N(S)=\sum_{\ell=1}^M X_\ell^S$. For fixed $y$, except on an
event of probability at most $2q^{-3}$, simultaneously for all $S\in\F$,
\begin{equation}\label{eq:good}
 |N(S)-a(S)|\le q^{34}\quad (|S|\le d),\qquad
 N(S)=0\quad (|S|>d).
\end{equation}
Indeed, for a small query the variance is at most $M/4$, and
$q^{34}-1\ge q^{34}/2$. Thus the failure probability is at most
$q^{-4}$ per small query. The probability of any large hit is at
most $qM2^{-80(d+1)}$ by \eqref{eq:large}.

On the event \eqref{eq:good} set
\begin{equation}\label{eq:move}
 y'_j=y_j+
        \sum_{\substack{S\in\F\\|S|\le d}}
                        (a(S)-N(S))\,c_j(S,\F).
\end{equation}
The displacement is an integer of magnitude at most
$q\cdot q^{34}\cdot q^4=D$. Thus $y'$ belongs to the full box
$\mathcal B=\{0,\ldots,W-1\}^H$. For each $T\in\F$ we have
\[
  L N(T)+\sum_{j=1}^H y'_j v_j^T
           =L a(T)+\sum_{j=1}^H y_j v_j^T
\]
by \eqref{eq:interp} and \eqref{eq:good}. The actual table built from
$X,y'$ therefore gives exactly the reference answer at every step.
This follows inductively, since equality of the earlier answers
forces the same next query. It includes repeats and the stopping
decision.

For fixed $X$ the map $y\mapsto y'$ is injective on the set where
\eqref{eq:good} holds. Indeed, equal images give the same actual
table, hence the same reference transcript and the same $\F$.
The two displacements in \eqref{eq:move} then agree. For any event
$E$ in transcript space, counting the preimages in $\mathcal I$ and
averaging over $X$ now give
\[
 P_i(E)\ \ge\ \frac{|\mathcal I|}{|\mathcal B|}
                    \big(P_{\rm ref}(E)-2q^{-3}\big).
\]
Since $|\mathcal I|/|\mathcal B|\ge1-2HD/W=1-2q^{-6}$, applying
the inequality also to the complement of $E$ proves part~(1).
\end{proof}

The construction in the first paragraph of this proof specifies
both input laws in advance. The translation is used only to count
histories. In particular no answer of the actual oracle is modified
during a run.

\begin{corollary}\label{cor:sep}
In Lemma~\ref{lem:transfer}, suppose $q\ge 8$ and put
$\theta_i=\E_{\mu_i}\OR$, with $\theta_0<\theta_1$.
If
\begin{equation}\label{eq:gap}
            \alpha(\theta_1-\theta_0)>2\eps+2(q^{-1}+q^{-2}),
\end{equation}
then $Q_{\rm add}(n,U,\eps)>q$.
\end{corollary}

\begin{proof}
Outside the two exceptional events of part~(2), success requires
$\hat a/U$ to lie in one of two fixed disjoint intervals according
to the input law. For each deterministic algorithm, the sum of the
probabilities of success on the two input laws is at most
$1+8q^{-3}+2q^{-60}<4/3$, by part~(1). Average over the random tape.
The input sets are finite, so measurability of the success event on
each input suffices. A pointwise success probability of at least
$2/3$ would give a sum of at least $4/3$.
\end{proof}

\section{The lower bound for unions}\label{sec:signals}

We first give a direct pair of laws at fixed error. This also records
the parameters used in the formalization. We then give a construction
for variable accuracy.

\begin{proposition}\label{prop:formal}
For every integer $n\ge 2^{114}$ put
$d=\lfloor\sqrt n/2^{50}\rfloor$, $q=2^d$ and
$U=q^{72}+q^{71}$. Then $U\le 2^{\lfloor\sqrt n\rfloor}$ and
\[
                        Q_{\rm add}(n,U,3/20)>q.
\]
\end{proposition}

\begin{proof}
We have $2^{100}d^2\le n\le q$. For the second inequality,
$\sqrt n/2^{50}-1\ge\lo n$ at $n=2^{114}$ and the difference is
increasing thereafter. Also $\lo U\le 72d+1\le\lfloor\sqrt n\rfloor$.

Put $p=2^{-90}d^{-2}$ and, for $0\le j\le 2d$, let
\[
  z_j=1024(j-d)^2,\qquad
  \kappa_j=\frac{(-1)^{d-j}\binom{2d}{j}}{\binom{2d}{d}(1-z_j)} .
\]
These are the square-node weights from the proof of
Bun and Thaler~\cite[Proposition~14]{BT}. Indeed, merging
the terms $j=d\pm s$ gives mass
$2(-1)^s(d!)^2/((1-1024s^2)(d-s)!(d+s)!)$ at $1024s^2$
for $1\le s\le d$, with a balancing term at one in
\eqref{eq:center}. The same weights follow from the interpolation
formula in \cite[Theorem~1]{JM} by retaining the nodes
$0,1,1024s^2$ in the integer interval $[0,1024d^2]$.
We use them as weights on Bernoulli parameters to make large
intersections sufficiently rare for Lemma~\ref{lem:transfer}.
We have $\kappa_d=1$ and
\[
 \sum_{j\ne d}|\kappa_j|\le 2\sum_{s=1}^\infty(1024s^2-1)^{-1}
 < 1/250 .
\]
For $1\le k\le d$,
\begin{equation}\label{eq:center}
                       \sum_{j=0}^{2d}\kappa_j(z_j^k-1)=0 .
\end{equation}
Indeed, $(z_j^k-1)/(1-z_j)$ is a polynomial in $j$ of degree at
most $2k-2$, and its difference of order $2d$ vanishes.

Mixtures of product laws that separate the mass of one pattern
also occur in Chen et al.\ \cite[\S5.1, (20)--(27)]{Chen} for
recovery from noisy Fourier measurements. Here we need exact
matching through degree $d$ and a bound on every higher inclusion
probability. Given a rate $u$, take the $n$ bits to be independent
Bernoulli variables with mean $u$. In the first law assign mass
$0.99\max(\kappa_j,0)$ to rate $p z_j$ for each $j$. In the second law
use $0.99\max(-\kappa_j,0)$. Fill each distribution to mass one at
rate $p$. Equation~\eqref{eq:center} says precisely that the rate
moments through degree $d$ agree. All rates are at most $2^{-80}$.
Thus \eqref{eq:small} and \eqref{eq:large} hold.

The first law assigns at least $0.99$ to rate zero. In the second
law all rates are at least $p$, so its probability of the zero
pattern is at most $\exp(-np)\le\exp(-1024)$. The result follows
from Corollary~\ref{cor:sep} with $\alpha=q/(q+1)$.
\end{proof}

\subsection{Varying the accuracy}

For $0\le\eps\le1/5$, set $w=\lo(1/\eps)$,
$m=\lfloor 2^{-80}n\rfloor$ and
\begin{equation}\label{eq:d}
           d=\left\lfloor\frac{\min\{m,\sqrt{mw},\lo U\}}{512}\right\rfloor.
\end{equation}
We may assume $m\ge1$. We use the convention $w=\infty$ at zero error.
The following elementary construction gives the required dependence
on $w$.

\begin{lemma}\label{lem:tensor}
If $d\ge4$, there are two laws satisfying \eqref{eq:small} and
\eqref{eq:large} with
\[
             \theta_1-\theta_0>2(2/5)^b,\qquad
  b=\max\{1,\min(\lfloor w/4\rfloor,\lfloor d/2\rfloor)\}.
\]
\end{lemma}

\begin{proof}
Put $r=\lfloor m/b\rfloor$ and $h=\lfloor\sqrt r/4\rfloor$.
We first approximate the indicator of zero on the integer grid
$\{0,\ldots,r\}$ by polynomials of degree at most $h$. If a polynomial
$P$ has grid error $E$ and sup norm $H$ on $[0,r]$, the Markov brothers'
inequality gives $\norm{P'}_\infty\le 2h^2H/r$. Every point of
$[0,r]$ is within distance one of a positive grid point. Thus
\[
              1-E\le H\le E+2h^2H/r\le E+H/8,
\]
and $E\ge 7/15$. By finite-dimensional duality there is a signed
measure $\nu$ on the grid with $\sum_j|\nu(j)|=1$ and $\nu(0)>2/5$,
annihilating all polynomials of degree at most $h$.

Lift the mass at $j$ to the uniform law on patterns of weight $j$
in $r$ coordinates. A monomial of degree $k\le h$ then has
conditional mean $\binom jk/\binom rk$, a polynomial in $j$
of degree $k$. The resulting signed measure therefore annihilates
these monomials. We now apply the dual tensor argument of
Sherstov and Thaler~\cite[Proposition~3.1 and Theorem~3.2]{ST}.
Take its tensor product on $b$ disjoint blocks.
Every monomial of total degree less than $b(h+1)$ has a block
of degree at most $h$, so the tensor annihilates it. In fact,
\[
      b(h+1)>\sqrt{mb/32}>d .
\]
Here $r\ge m/(2b)$, $b\ge\min(w/8,d/3)$, and the last inequality
uses both $d\le m/512$ and $d\le\sqrt{mw}/512$.

The tensor has total mass zero and $\ell_1$ norm one. Double
its positive and negative parts to obtain two probability laws. Their
difference at the zero pattern is $2\nu(0)^b$. Pad to $n$ bits with
zeros and apply a uniform random permutation of the coordinates.
This preserves the difference at zero and all required equalities.
Since the weight is at most $br\le m$, an order-$k$ monomial has
mean at most $(m/n)^k$ under either law.
\end{proof}

\begin{proof}[Proof of the lower bound in Theorem~\ref{thm:main}]
Every algorithm needs at least $n/3$ queries. Compare the input
of empty sets to one in which just a uniformly chosen set equals
$[U]$. Until its singleton is queried, both transcripts agree.
The two success intervals are disjoint, so the probability of such
a query must be at least $1/3$.

This proves the required logarithmic lower bound if $m=0$, if
$d<\lo n$, or if $d$ is bounded by an absolute constant. Indeed,
$m=0$ implies $n<2^{80}$. For $m\ge1$ we have $m\ge 2^{-81}n$, so
the minimum in \eqref{eq:rate} is $O(1+d)$ by \eqref{eq:d}, hence
$O(\lo(n+1))$ in these cases. In all other cases set $q=2^d$.
Then $n\le q$ and $U\ge q^{512}$. In particular,
$\alpha\ge(1-U_*/U)q/(q+1)=1-o(1)$.
By Lemma~\ref{lem:tensor} the gap $g=\theta_1-\theta_0$ exceeds
$4\eps$. For $b=1$ this follows from $\eps\le1/5$, and for
$b\ge2$ from $\eps\le2^{-4b}$. Moreover
\[
       qg>2\cdot 2^d(2/5)^{d/2}\longrightarrow\infty .
\]
Thus \eqref{eq:gap} holds for all sufficiently large $d$, uniformly
in the other parameters. Corollary~\ref{cor:sep} and \eqref{eq:d}
give the lower bound. A relative estimate is also an additive one.
\end{proof}

\section{Upper bounds}\label{sec:upper}

We recall two exact methods. First, ordinary inclusion--exclusion
costs $2^n-1$ queries. Second, one can learn the histogram of
patterns in at most $nU$ queries. This is the algorithm of Nakamura and Abe
\cite[\S3.1, p.~162]{NA}. If $m_X$ counts the rows with support
$X$, then evaluating $\sum_X m_X\prod_{i\notin X}z_i$ at
$z=\one_{[n]\setminus S}$ gives $C(S)$, with the first
evaluation $C(\varnothing)=U$ supplied. See also
\cite[Theorem~3.2]{CH} applied to the coverage function
$S\mapsto U-C(S)$ of the complementary sets.
Here is the direct argument. Subtract the known contribution of every pattern already
recovered. Starting with the empty set, scan the $n$ indices, adjoining
an index whenever the residual count of the enlarged set is positive.
A rejected index cannot become admissible after more indices have
been added. Thus every remaining element in the final intersection
has exactly the pattern just found. Remove all copies of it, whose
number is its residual count, and repeat until no elements remain.

For the approximation bound, we give details of a standard argument
using the small-error approximate degree of $\OR$ and sampling
of coefficients. The required weight bound also follows from
Huang and Viola~\cite[Corollary~1.10 in the preprint]{HV}:
complementing the inputs of their AND approximant costs at most
a factor $2^D$ in weight for degree $D$, and subtracting the error
at zero at most doubles the uniform error. We include the degree estimate to specify both
the accuracy and the behavior at the zero pattern. For the general
degree theorem for symmetric functions see de Wolf~\cite[Theorem 1]{W}.
For the passage from weight to sparsity see, for example,
\cite[Remark 3.11]{CDL}.

\begin{lemma}\label{lem:degree}
If $0<\eps\le1/5$ and $w=\lo(1/\eps)\le n$, there is a polynomial
$P$ of degree $D\le n$, $D=O(\sqrt{nw})$, such that
\[
      P(0)=0,\qquad |P(j/n)-1|\le\eps/4\quad(1\le j\le n).
\]
The sum of the absolute values of its coefficients is at most
$2(8\mathrm e)^D$.
\end{lemma}

\begin{proof}
Let $a=\lceil\lo(4/\eps)\rceil$. If $a\ge n$ use exact interpolation.
Otherwise for each $r=2^j a<n$, $j\ge0$, put
\[
 D_r=\lceil 3a\sqrt{n/r}\rceil,\qquad
 B_r(s)=
 \frac{T_{D_r}((n+r-2s)/(n-r))}
      {T_{D_r}((n+r)/(n-r))},
\]
where $T_k$ is the Chebyshev polynomial of the first kind.
Then $B_r(0)=1$, $|B_r|\le1$ on $[0,n]$ and
$|B_r|\le2\exp(-6a)$ on $[r,n]$. The last bound follows from
\[
 \operatorname{arcosh}\frac{n+r}{n-r}
   =2\operatorname{artanh}\sqrt{r/n}\ge 2\sqrt{r/n}.
\]
Define $P$ by
\[
                  1-P(s/n)=
       \prod_{i=1}^a(1-s/i)\prod_r B_r(s).
\]
The degree is $O(\sqrt{na})$ by summing a geometric series.
For integer $s\in[1,a]$ the right side vanishes. For an integer
$s>a$, let $h$ be the number of thresholds $r\le s$. Then $h\ge1$
and $s\le2^h a$. The first product has absolute value
$\binom{s-1}{a}\le(\mathrm e\,2^h)^a$. Multiplying by
$(2\exp(-6a))^h$ gives at most $2^{-a}$. If the degree exceeds $n$,
replace $P$ by its interpolant of degree at most $n$ on the grid.
In every case $P$ is nonconstant since $P(0)=0$ and $P(1)>0$.

To see the coefficient bound, interpolate the final polynomial at
the $D+1$ nodes $t_j=\lfloor jn/D\rfloor/n$. Consecutive nodes
are separated by at least $1/(2D)$. The sum of the absolute
coefficients of the $j$th Lagrange basis polynomial is at most
\[
                       \frac{2^D(2D)^D}{j!(D-j)!}.
\]
Summing over $j$ and using $D!\ge(D/\mathrm e)^D$ and
$|P(t_j)|\le2$ gives the assertion.
\end{proof}

\begin{proof}[Proof of the upper bound in Theorem~\ref{thm:main}]
For $w\ge n$ the two exact methods suffice. Otherwise take
$P(t)=\sum_{j=1}^D a_jt^j$ as in Lemma~\ref{lem:degree} and put
$B=\sum_j|a_j|$. Choose $j$ with probability $|a_j|/B$, then draw
$j$ independent uniform indices from $[n]$ and let $S$ be the set
of distinct indices drawn. For each pattern $x$ the random variable
\[
                      B\,\operatorname{sgn}(a_j)x^S
\]
has mean $P(\sum_i x_i/n)$ and is zero at the zero pattern.
Hoeffding's inequality and a union bound over all $2^n$ patterns
give a fixed list of $O((n+1)B^2/\eps^2)$ signed terms whose average
differs from this mean by at most $\eps/2$ everywhere.
Averaging over the population now costs one query per term.
The error on each nonzero pattern is less than $\eps$, with zero
error elsewhere. This proves the relative bound.

The logarithm of the list length is $O(\lo(n+1)+\sqrt{nw})$ since
$w\le n$. Taking the better of this construction and the two
exact methods proves \eqref{eq:rate}. This is a deterministic
existence argument in the query model. For example, one could
enumerate the supports and solve the finite inequalities for the
coefficients at a slightly smaller rational error.
\end{proof}

\section{Larger approximation factors}\label{sec:factor}

It is natural to ask whether a weaker notion of approximation
allows a polynomial number of queries. For $\rho\ge2$, let $Q_\rho$
be the minimum worst-case number of queries for
$a\le \hat a\le\rho a$ with probability at least $2/3$ on each input.

\begin{theorem}\label{thm:rho}
Uniformly for $\rho\ge2$ and $n,U\ge1$,
\[
 \lo(1+Q_\rho)\asymp \lo(n+1)+
              \min\{\lo(U+1),\sqrt{n/\rho}\}.
\]
\end{theorem}

\begin{proof}
For the upper bound suppose $2\le\rho<n$, since summing the singleton
counts gives factor $n$. Take $D=\lceil4\sqrt{n/(\rho-1)}\rceil$.
If $D\ge n$, use exact inclusion--exclusion. For $D<n$, put
\[
  H(s)=T_D\left(\frac{n+1-2s}{n-1}\right),\qquad C=H(0).
\]
Since $C\ge 1+2D^2/n$, the polynomial
$\frac98(C-H(s))/(C-1)$ vanishes at zero and takes values in
$[9/8,(9/8)(1+(\rho-1)/16)]$ on $[1,n]$. This interval has
distance at least $1/8$ from the complement of $[1,\rho]$.
As a polynomial in $s/n$ its coefficient norm is at most
$n(8\mathrm e)^D$ by the interpolation argument above.
The same sampling proof with uniform error $1/16$ now applies.
Together with exact recovery for small $U$ this gives the upper bound.

For the lower bound, the singleton test still costs at least $n/3$.
Take $m=\lfloor2^{-80} n\rfloor$ and
$d=\lfloor\min\{\sqrt{m/\rho},\lo U\}/512\rfloor$.
We need only consider $d$ large with $d\ge4\lo(n+1)$, since otherwise
the singleton bound suffices. For a degree-$d$ approximation to
the indicator of zero on $\{0,\ldots,m\}$, the derivative estimate in
Lemma~\ref{lem:tensor} gives grid error at least
$(1-u)/(2-u)$, where $u=2d^2/m$. Lift the two dual laws to $n$ bits
by uniform subsets conditional on weight. They satisfy
\eqref{eq:small}--\eqref{eq:large} with
\[
 \theta_1-\theta_0\ge 1-\frac{u}{2-u},\qquad
 \theta_1-\rho\theta_0\ge 1-\frac{\rho u}{2-u}>\frac{9}{10}.
\]
The last inequality uses $\theta_0\le1-(\theta_1-\theta_0)$.
Our assumption on $d$ implies $\sqrt{m/\rho}\ge512d$, hence
$\rho\le n$. As $q=2^d\ge(n+1)^4$ and $U\ge q^{512}$,
the two typical intervals in Lemma~\ref{lem:transfer} remain disjoint
after enlarging each value to its acceptable factor interval.
Indeed $\alpha(\theta_1-\rho\theta_0)>(1+\rho)(q^{-1}+q^{-2})$.
The proof of Corollary~\ref{cor:sep} finishes the argument.
\end{proof}

\section{Exact recovery for small universes}\label{sec:exact}

The logarithm in Theorem~\ref{thm:main} conceals a substantial
difference between choosing the query list in advance and using
earlier answers. We make this explicit for exact union size.

\begin{proposition}\label{prop:fixed}
Let $r=\min\{n,1+\lfloor\lo U\rfloor\}$ and
$B=\sum_{j=1}^r\binom nj$. The least number of nonadaptive
deterministic queries for exact union size is $B$. A randomized
nonadaptive list with success probability at least $2/3$ requires
at least $B/3$ queries in the worst case.
\end{proposition}

\begin{proof}
The deterministic assertion follows from the proper-intersection
bound of Melkman and Shimony~\cite[Proposition~1.2]{MeS}
and the alternating construction for functions of strength
$t$~\cite{DFS,FP}. For the projection argument below see in
particular \cite[Proposition~2]{FP} and \cite[Lemma~3.3]{KLS}.
The upper bound follows also from \cite[Theorem~4.1(i)]{NA}
under the polynomial encoding of Section~\ref{sec:upper}, or
from the itemset deduction bounds of Calders and Goethals~\cite{CG}.
We give the argument including the randomized consequence.

If two pattern histograms differ, some intersection count differs by
inclusion--exclusion. Take an inclusion-minimal such set $T$
and let the difference be $b\ne0$. Project onto the coordinates in
$T$. For each $S\subseteq T$ the difference of the counts of
elements whose projected support is exactly $S$ is
$(-1)^{|T|-|S|}b$, by inversion. Hence each table has at least
$2^{|T|-1}$ elements. Thus all queries through order $r$ determine
the entire histogram.

Conversely, for nonempty $T$ with $|T|\le r$, use one copy of
each even subset of $T$ as the list of supports in one table and
one copy of each odd subset in the other. Pad equally to $U$.
The answers differ only at $T$, and the union sizes differ by one.
A deterministic list must include $T$. A randomized list must
include it with probability at least $1/3$, by running on both
inputs with the same random tape. Sum over $T$.
\end{proof}

\begin{theorem}\label{thm:small}
For $1\le U\le n$, the randomized adaptive query complexity of
exact union size is $\Theta(nU)$.
\end{theorem}

\begin{proof}
It remains to prove the lower bound. The singleton argument suffices
for bounded $U$. Otherwise set $m=\min\{U-1,\lfloor n/3\rfloor\}$
and $N=n-m-1$. Include the $m$ anchor sets $\{1\},\ldots,\{m\}$
and one set $\{m+1,\ldots,U-1\}$, possibly empty. The other $N$
sets are singletons with independent uniform labels in $[m]$.
Call this the original input. Choose one of these $N$ sets uniformly
and change its label to $U$. The union size goes from $U-1$ to $U$,
since every old label has an anchor.

Except for queries with known answers, the oracle tests whether
all indicated labels are equal. Simulate it by pair comparisons.
Maintain the components joined by successful comparisons, skipping
tests inside a component. Stop processing a query at the first
inequality. In a run of $q$ queries there are at most $q$ failed
comparisons and at most $n$ successful ones. Fix an order for
the simulation. No inference of equality beyond the components
is needed.

Fix the random tape, an index $i$ among the $N$ sets and all labels
except its own. Consider the comparison path with label $U$ at $i$.
Let $h$ be the number of distinct old labels compared with $i$ on
that path. Until the first successful comparison involving $i$
on the original input, the two paths agree. The probability of
such a success is $h/m$. Moreover the expected number of comparisons
involving $i$ on the original input is at least
\[
                  \sum_{j=0}^{h-1}(1-j/m)\ge h/2,
\]
by considering the first test against each of these distinct
labels in order. This remains valid if a query tests several
components. Before the first success involving $i$ its component
is a singleton.

Average and sum over $i$. Each pair comparison is counted at most
twice. For a uniformly chosen change, the probability of different
transcripts is at most $4(q+n)/(mN)$. By the two success guarantees
it is at least $1/3$. Thus $q\ge mN/12-n$. For $U\ge 120$ we have $N\ge n/2$,
$m\ge U/4$, so $q\ge nU/96-n\ge nU/480$.
For $U<120$ use $q\ge n/3$.
\end{proof}

For $U=n$, Proposition~\ref{prop:fixed} gives
$2^{\Theta((\lo n)^2)}$ for nonadaptive exact recovery, while
Theorem~\ref{thm:small} gives order $n^2$. Pair comparison lower
bounds also occur in clustering, for instance in
\cite[Theorem 2]{MS}. For limited rounds of pair queries,
including estimation of the number of parts, see
\cite[Theorem~3.1 and Appendix~A]{CDS}. Here the algorithm may
use any number of rounds. It only has to distinguish
two possible values of the union size and may test arbitrarily many
labels for equality in a single query.

\section{Formal verification}

The declaration \texttt{LN.arbitrary\_coins} in the ancillary Lean~4
files gives the fixed-accuracy lower bound of
Proposition~\ref{prop:formal}, with $U$ existentially quantified
and the displayed choice as witness. It allows any probability
space of random tapes and requires only measurability of the success
event for each input. A deterministic
query tree may stop with any real estimate or request any subfamily
and continue along a branch indexed by the exact integer answer.
The inputs in the conclusion are actual subsets of a common finite
type.

The formal proof uses the rate mixture in \eqref{eq:center}, the
nonempty-query identities in Lemma~\ref{lem:interp} and the injection in
\eqref{eq:move}. It bounds the probability of a classification error
directly at a fixed separating threshold. To handle arbitrary tapes
it partitions the seed space according to the binary vector of
successes on all inputs. This is a finite partition and one
representative tree per nonempty class preserves every success
probability. The proof uses $U=q^{72}+q^{71}$ as the witness for the existential
quantifier on $U$. Its error estimates are specialized to this
choice. In particular Lemma~\ref{lem:transfer} and
Corollary~\ref{cor:sep} in their stated generality, the dependence
on accuracy in Theorem~\ref{thm:main}, and
Sections~\ref{sec:upper}--\ref{sec:exact} are proved only on paper.
The model selection reduction in Theorem~\ref{thm:selection} is
also a written proof.

\section*{Earlier version}
Our earlier preprint \emph{The query complexity of adaptive
approximate inclusion--exclusion} (\doi{10.5281/zenodo.25209255})
contains the union estimates. This version adds the application to
model evaluation and the reduction for choosing between two pools.

\section*{Use of AI}
This work was prepared with the assistance of a multi-agent system
using models from OpenAI, Anthropic, and Google.

\end{document}